# How much of a simulated obstacle strength is the simulation? Setup bias in molecular dynamics of dislocation–defect interactions in tungsten

Suchandrima Das

Department of Materials Engineering, Indian Institute of Science, Bengaluru 560012, India

Corresponding author: suchandrima@iisc.ac.in

## Abstract

Molecular dynamics (MD) simulations of a dislocation overcoming a defect are the main source of obstacle strengths for crystal plasticity and dislocation dynamics models of irradiated tungsten, yet published critical stresses for nominally similar obstacles differ by factors of four or more. We ask how much of a reported MD obstacle strength reflects the obstacle and how much the simulation. We compiled 869 critical resolved shear stresses from 23 MD studies of W, recording the full simulation setup for each value, and added controlled simulations of 2 and 3 nm voids with three interatomic potentials and two strain rates. As reported, void and bubble strengths show no relation to obstacle size ($R^2 = 0.05$). Bacon–Kocks–Scattergood normalisation, which accounts for the dislocation line length, collapses them onto a single line ($R^2 = 0.78$; slope 0.21, 95% confidence interval 0.15–0.25 from a study-level bootstrap), and within-study tests confirm that line length is the dominant setup variable for strong, discrete obstacles. The remaining offsets are systematic by study, spanning −21% to +24%. The controlled runs show that several common setup choices produce offsets of this size. The critical stress is independent of strain rate between $10^7$ and $10^8$ $s^{-1}$ but the friction stress is not, so values without a rate-matched friction subtraction drift upward with rate; reading the raw rather than the time-averaged peak adds a thermal-noise offset of about 200 MPa (10–16%) in our cells; and changing the potential from EAM to MEAM lowers the strength of the same void by 23% with an unchanged mechanism. A machine-learning model trained on the literature cannot predict a study's offset from its setup, showing that controlled calibration is needed to attribute such biases. We propose a correction to a common reference, a normalised obstacle strength that maps onto the dispersed-barrier coefficient, and a reporting checklist, and we release the curated database.

**Highlights**

- Database of 869 MD obstacle strengths for W from 23 studies, with full setup metadata
- Line-length normalisation collapses void and bubble data ($R^2$ 0.05 to 0.78)
- Remaining study offsets of ±20% are systematic and traced to setup choices
- Friction stress, peak reading and potential each bias strengths by 10–25%
- Correction scheme, normalised obstacle strength and reporting checklist

# 1 Introduction

Tungsten is the plasma-facing armour of choice for the divertors of ITER and DEMO [1]. In service it is irradiated by neutrons and by hydrogen and helium from the plasma, which produce voids, gas bubbles, dislocation loops and, through transmutation, Re- and Os-rich clusters [2]. These defects obstruct dislocation glide, harden the material and raise its ductile-to-brittle transition temperature [3]. Predicting this hardening with crystal plasticity or dislocation dynamics models requires the strength of each obstacle type as an input, usually as the coefficient $\alpha$ of the dispersed-barrier hardening model or as a critical resolved shear stress [4–9].

Because these obstacles are only a few nanometres across, their strengths cannot be measured directly, and molecular dynamics has become the standard source. Since Osetsky and Bacon introduced the periodic array of dislocations for this purpose [10], at least 23 MD studies have reported critical stresses for dislocations in W passing voids, He and H bubbles, He–vacancy clusters, loops, precipitates and solute clusters [11–33]. Each study, however, makes its own choices of dislocation line length, strain rate, temperature, interatomic potential and analysis. Values for nominally similar obstacles therefore disagree widely. A 4 nm void at 600 K, for instance, is reported to resist glide with 411 MPa in one study [11] and 1837 MPa in another [13], a factor of 4.5. Without a common reference, it is difficult for a modeller to tell how much of such a difference reflects the obstacle and how much the simulation setup.

The effect of individual setup variables has been examined within single studies. The dependence on line length follows from the theory of Bacon, Kocks and Scattergood (BKS) [34] and has been checked for W by several groups [13,27]. Strain-rate effects have been examined for loops in W [16,17] and more extensively in bcc Fe [35], and potentials have been compared for loops in Fe [36]. What is missing is a quantitative account of how these choices combine across the published literature for any one material, and of how much of the remaining disagreement can be traced to each.

The premise of this work is that a reported MD obstacle strength is not an intrinsic property of the obstacle: it is the obstacle seen through a particular simulation, and the two need to be separated before values are compared or passed to higher-scale models. We provide that separation for W. We compiled a database of every MD critical stress for dislocation–obstacle interactions in W that we could find, with the full simulation setup recorded for each value. We test how far BKS normalisation reconciles the void and bubble data, examine the residual offsets between studies, and use controlled simulations, varying only the strain rate, the interatomic potential and the void size at fixed geometry, to identify setup choices that produce offsets of the observed size. From the results we derive a correction to a common reference, a normalised obstacle strength that maps onto the dispersed-barrier coefficient, and a reporting checklist. The database is released with the paper.

# 2 Database construction

**2.1 Literature search.** Studies were collected by three complementary routes: forward citation searches from seven anchor papers on dislocation–obstacle interactions in W, backward searches of the reference lists of every paper retained, and keyword searches in Google Scholar and Scopus (combinations of *tungsten*, *molecular dynamics*, *dislocation*, and an obstacle term: *void*, *bubble*, *loop*, *precipitate*, *hydrogen*, *helium*, *rhenium*). The search was continued until new searches returned no further eligible studies. In total 82 full texts were assessed and 23 met the inclusion criteria; the reason for each exclusion is logged with the dataset (Fig. S1 gives the flow of records).

**2.2 Inclusion criteria.** MD or molecular statics; W or a W-based alloy; a dislocation passing a discrete obstacle (or a solute atmosphere, kept as its own class); at least one reported critical stress, or a stress–strain curve it can be read from. Excluded: energetics only, cascades, tensile or nanoindentation tests, fracture, and dislocation dynamics.

**2.3 Schema.** One row per simulated condition, 37 fields in five groups: defect (type, size, gas/V ratio, decoration), dislocation (character, Burgers vector, glide plane), conditions (T, strain rate, interaction number), geometry (line length L, box, boundary method, impact geometry), method (potential, code, loading mode), and provenance (data source, extraction method, confidence, notes). Table S2 lists the fields.

**2.4 Extraction.** Where a study tabulates or states its critical stresses, these were transcribed directly (372 rows, 43%) and checked against the source by the author. The remaining values (497 rows, 57%) were digitised from figures with a scripted pipeline: colour masks isolate each data series, markers are located by template matching, and the axes are calibrated from the tick labels. Where a study reports the same quantity in both a figure and the text, the digitised values agree with the printed ones to within a median of 1–2 MPa and at most 2.5%. Markers that overlap or are partly hidden were read by eye and flagged as low confidence (54 rows, 6%); every row carries its source (figure, table or text) and a confidence flag. All values flagged during extraction (72 rows) were re-read against the source figures; eight changed by more than 2%, the largest by 10–12% for two stresses below 110 MPa, where the reading resolution of the figure is the limit. One duplicated value was removed.

**2.5 Coverage.** The database holds 869 critical-stress values from 23 studies published between 2010 and 2026, plus the eight calibration runs of this work (Section 3.5). Table 1 groups them by obstacle class:

**Table 1.** Database coverage by obstacle class (literature values only).

| Obstacle class | Rows | Studies |
| --- | --- | --- |
| Voids, He/H bubbles, He–V clusters | 273 | 12 |
| Precipitates and solute clusters | 255 | 5 |
| Dislocation loops | 208 | 5 |
| Small gas clusters, single solute atoms and solute atmospheres | 131 | 4 |
| Other (He2V–SIA control cases, a non-intersecting ⟨100⟩ loop) | 2 | 2 |
| **Total** | **869** | **23** |

The literature is strongly concentrated in a few setups (Fig. 1). Edge dislocations account for 95% of the rows (824 of 869; 42 screw, 3 mixed). Every published value uses an EAM-type potential (15 parameterisations), and most rows come from the Bonny et al. family of potentials. The line length L (or, for single solute atoms, their spacing along the line) spans 1.6–55 nm, the nominal strain rate $10^6$–$10^9$ $s^{-1}$ (with clusters at $10^7$ and $10^8$ $s^{-1}$), and the temperature 0–1500 K. This narrow and uneven coverage is what makes comparisons between studies difficult, and it also limits what any data-driven model can learn from the set (Section 4.9).

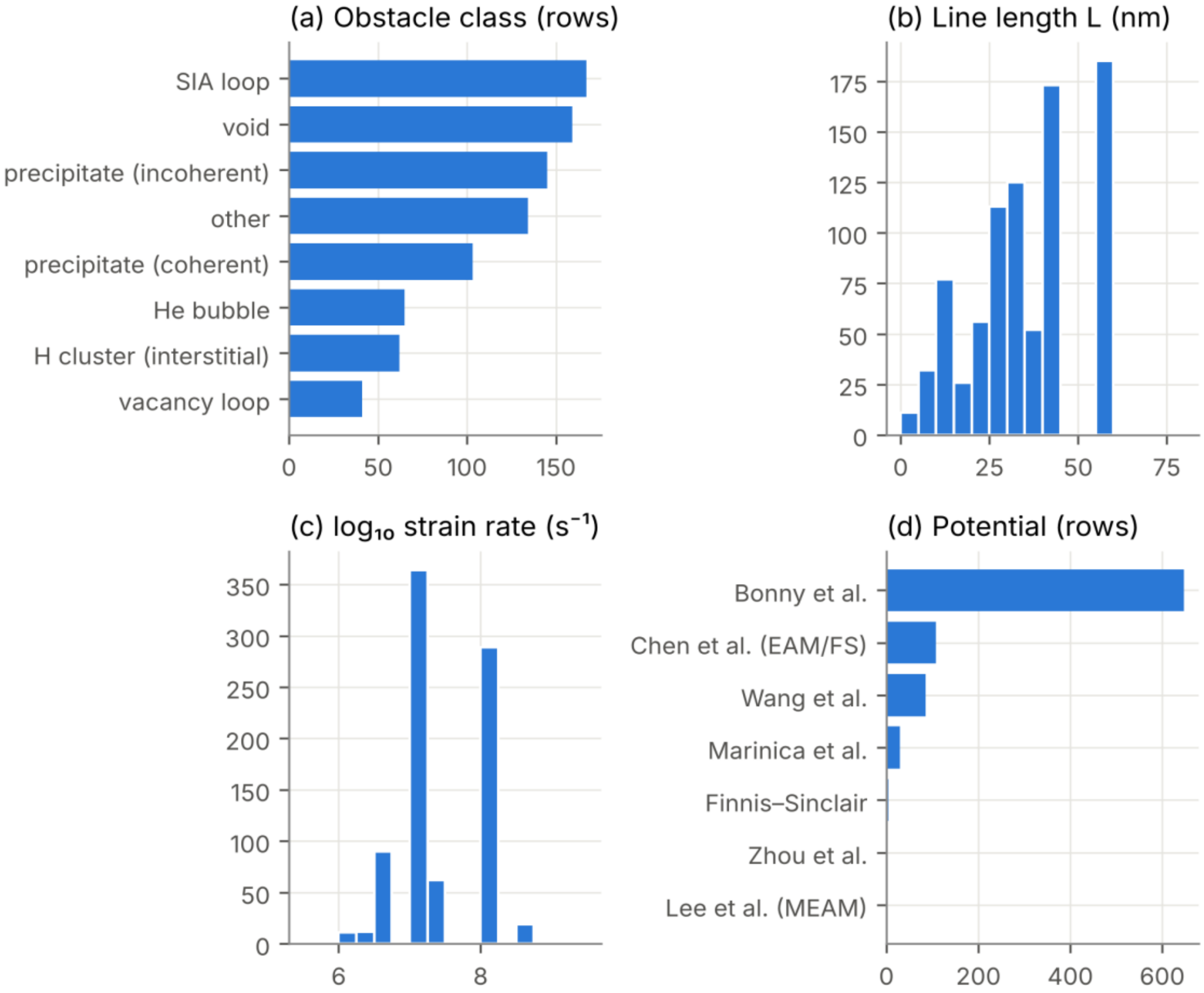

**Fig. 1.** Coverage of the database: (a) rows by obstacle class; (b) dislocation line length L; (c) nominal strain rate; (d) interatomic potential.

**2.6 Data quality.** Inconsistencies within individual papers (a value in the text that differs from the same value in a figure, or two figures that disagree) are recorded in the notes field rather than resolved; four such cases were found. The defect-free glide stress $\tau 0$ is the setup quantity most often absent, usually because the original study did not need it: the authors subtracted it themselves in 131 rows, we subtracted a $\tau 0$ reported in the same study in 202 rows, and for the remaining 536 rows no $\tau 0$ is reported. The consequences are tested in Section 4.

## 3 Normalisation and analysis methods

**3.1 Excess stress.** The quantity compared across studies is the obstacle contribution $\Delta\tau = \tau c - \tau 0$, where $\tau c$ is the critical (peak) resolved shear stress for the dislocation to pass the obstacle and $\tau 0$ the stress needed to move the same dislocation through the defect-free crystal under the same conditions. Where the authors did not subtract $\tau 0$, we use the $\tau 0$ from a defect-free run in the same study. Where none is reported, $\tau 0$ is taken as zero and the row is flagged; the effect of this choice is tested by repeating the analysis without these rows. Because $τ0$ rises with strain rate while $τc$ does not (Section 4.5), $τ0$ must come from a run at the same rate as $τc$.

**3.2 BKS normalisation.** For an edge dislocation bypassing impenetrable obstacles of diameter $D$ at spacing $L$, Bacon, Kocks and Scattergood give

$$\Delta\tau\, L / (\mu\, b) = A\,[\,\ln(\bar{D}/b) + B\,], \text{ with } \bar{D} = (1/D + 1/L)^{-1}.$$

Isotropic theory gives $A = 1/2\pi$ for an edge dislocation. We take $b = 0.2741$ nm and $\mu = 160$ GPa for all rows (the anisotropic or paper-specific $\mu$ is a sensitivity test), and fit $A$ and $B$ by least squares on $y = \Delta\tau L/\mu b$ against $x = \ln(\bar{D}/b)$. Because values from one study share its setup and are not independent, the uncertainty of the fitted slope is estimated by a study-cluster bootstrap (whole studies resampled with replacement, 5000 times), and the fit is repeated with each study weighted equally and with a separate offset for each study.

**3.3 Residuals and setup bias.** Fractional residual $r = (\Delta\tau_{obs} - \Delta\tau_{BKS})/\Delta\tau_{BKS}$. Paper-mean residuals and their spread, regressed against log strain rate, temperature, potential and boundary method, using paper as a random effect so that large studies do not dominate.

**3.4 Within-study tests.** Papers that vary one setup variable at fixed everything else: line length [13,26,27,29,31–33], strain rate [16], boundary method (fixed vs periodic boundaries) [13].

**3.5 Calibration simulations.** To separate the effects of strain rate and interatomic potential from everything else, one obstacle geometry was simulated under controlled variations (Table 3), using the simulation cell of our earlier work [17,18]. The cell contains an edge dislocation with Burgers vector ½[111] (X-axis), line direction [112] (Y-axis) and slip plane (110) (X–Y plane), introduced in the middle of the cell. Periodic boundary conditions are applied along X and Y, giving an infinite array of parallel dislocations with line length $L = 10$ nm. The cell measures 54 × 10 × 27 nm and contains 944,463 atoms, and it was rescaled to the 300 K lattice parameter of each potential. Two blocks of atoms at the top (Block A) and bottom (Block B) of the cell are kept immobile. A spherical void of 2 nm diameter (268 vacancies) is placed on the slip plane 27 nm ahead of the dislocation along X. Block B is kept fixed while Block A is sheared at 300 K with a constant strain rate of $10^{-5}$ $ps^{-1}$ ($10^7$ $s^{-1}$) or $10^{-4}$ $ps^{-1}$ ($10^8$ $s^{-1}$). The shear stress is obtained from the x-component of the interaction force between Block A and the mobile atoms (group/group calculation in LAMMPS [37]), divided by the area of the cell's X–Y face, and is recorded continuously as the dislocation approaches, passes and leaves the void.

Three potentials were used: the Bonny et al. (2014) W–H–He EAM1 [38], used in our earlier work; the Zhou et al. (2004) EAM [39]; and the Lee et al. (2001) second-nearest-neighbour MEAM [40], whose W parameters we checked against the original publication. Bonny was run at $10^7$ $s^{-1}$ with three velocity seeds and at $10^8$ $s^{-1}$, Zhou at $10^7$ and $10^8$ $s^{-1}$, and MEAM at $10^8$ $s^{-1}$. Each void run has a void-free reference at the same rate to give $τ0$, and a 3 nm void run (Bonny, $10^8$ $s^{-1}$) tests the size scaling. Lower rates were not repeated because a separate test in the same cell family (a 2 nm vacancy loop, $L = 40$ nm, Bonny EAM) gave the same pinning stress at $10^6$ and $10^7$ $s^{-1}$ [17]. For the MEAM runs LAMMPS cannot compute the pairwise group–group force, so the total force on Block A was used instead. Repeating the Bonny $10^8$ $s^{-1}$ run with this measure gave an identical trajectory and a stress higher by 2.5% plus 20 MPa throughout, and the MEAM stresses are converted to the pairwise basis with this relation, which adds an uncertainty of about ±30 MPa (2%) to them. The peak stress is reported as the mean ± s.d. of the maxima of running averages over 1–20 ps windows, which removes thermal noise; the raw maximum is reported alongside it (Section 4.6). Dislocation structures were analysed in OVITO [41] using common neighbour analysis.

**3.6 Data-driven check.** As a supporting test, gradient-boosted trees and a linear regression were trained to predict the BKS residual from ten setup and obstacle descriptors (listed in Section 4.9) and evaluated by leave-one-study-out cross-validation, in which every value from the test study is withheld during training. The test asks whether setup variables carry information about a study's offset that transfers to an unseen study; it is not intended as a predictive model of $\tau c$.

## 4 Results

**4.1 Raw scatter.** The comparison starts with the class that has the most data and the clearest theory: voids and gas bubbles ($He/V \leq 3$) on edge dislocations in pure W, first interaction, impact through the centre, at finite temperature. This subset holds 177 values from 11 studies, including our own runs. Plotted as reported (Fig. 2a), the obstacle stress shows almost no relation to obstacle size: a fit of $\Delta\tau$ against $\ln D$ gives $R^2 = 0.05$, and at a fixed diameter of 2 nm the reported values range from about 300 to 3000 MPa. Taken at face value, the literature does not say how strong a 2 nm void in W is.

**4.2 BKS collapse.** Most of this scatter is geometry. Plotted in BKS variables (Fig. 2b), the same values fall about a single line, $y = 0.207x - 0.003$ with $R^2 = 0.78$. The intercept is indistinguishable from zero, so the scaling reduces to $y \approx A \ln(\bar{D}/b)$. The main reason for the collapse is the line length: $L$ spans 7–42 nm across the studies, and since $\Delta\tau \propto 1/L$ at fixed $\bar{D}$, studies with short dislocations report proportionally higher stresses for the same obstacle. Because the 177 values come from only 11 studies, and values from one study share its setup, we estimated the uncertainty of the slope by resampling whole studies (study-cluster bootstrap, 5000 resamples): $A = 0.21$ with a 95% confidence interval of 0.15–0.25. Weighting each study equally gives $A = 0.19$, and restricting the fit to rows whose friction stress is known (67 rows, 5 studies) gives $A = 0.25$ with $R^2 = 0.75$, so the collapse does not depend on the rows without $\tau 0$. The pooled slope is therefore at or modestly above the isotropic edge value $1/2\pi = 0.159$; the data do not establish a larger discrepancy. Within individual studies, however, the size dependence is steeper: a fit with a separate offset for each study gives $A = 0.24$, and the slopes of single studies range from 0.20 to 0.35. Our own 2 and 3 nm voids show the same (Section 4.5). Elastic anisotropy is small in W and cannot account for this. Likely contributions are the energy of the surface step created when a void is cut and the attachment of the dislocation core to the void surface before release (Section 4.6), neither of which the line-tension estimate includes. The choice of $\mu$ enters $A$ directly ($A \propto 1/\mu$), so the value used here, 160 GPa, must be kept when the fit is applied.

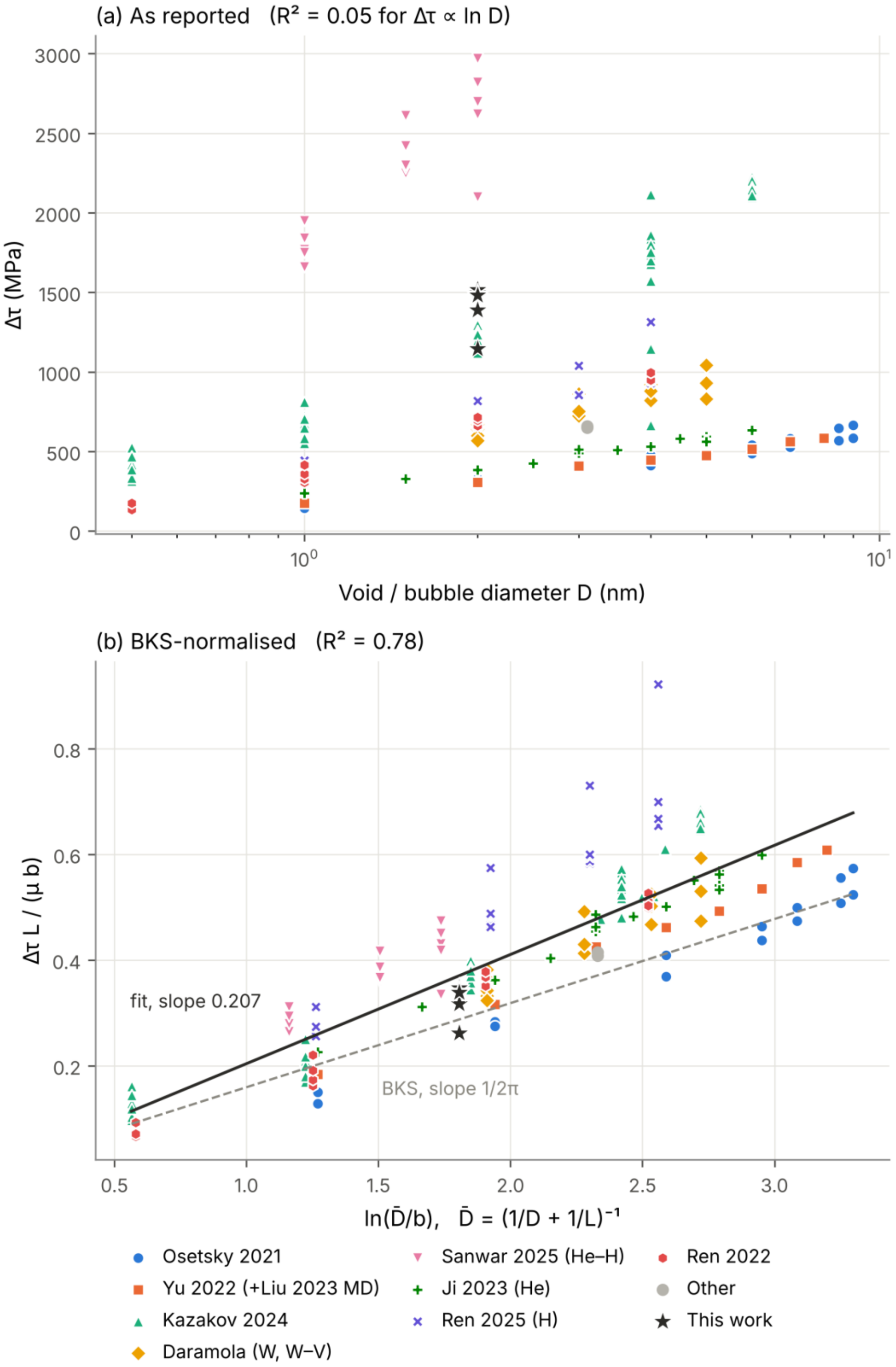

**Fig. 2.** Void and bubble strengths in W (177 values, 11 studies). (a) Obstacle stress $\Delta\tau$ against diameter as reported. (b) The same data in BKS variables, with the least-squares fit (solid) and the isotropic edge prediction with slope $1/2\pi$ (dashed). Stars: calibration runs of this work.

**4.3 Residuals are systematic by study.** What the collapse leaves behind is not random. Within each study the fractional residual $r = (\Delta\tau - \Delta\tau_BKS)/\Delta\tau_BKS$ varies by 3–19% (s.d.), but the study means range from −21% to +24% (s.d. 16%; Table 2). Each study is offset from the common line as a whole, as expected if part of its setup shifts every value it reports.

**Table 2.** Study-mean fractional residuals from the BKS fit for voids and bubbles, with the setup of each study. $\tau0$ handling: whether the defect-free glide stress was subtracted by the authors, subtracted here from a value in the same study, or not reported.

| Study | Rows | Mean residual | Rate ($s^{-1}$) | L (nm) | $\tau0$ handling | Potential |
| --- | --- | --- | --- | --- | --- | --- |
| Osetsky 2021 [11] | 14 | −0.21 | 5e6 | 42 | not reported | Marinica EAM |
| Yu 2022 (+Liu 2023) [12,23] | 8 | −0.21 | 5e6 | 42 | not reported | Chen EAM |
| Ren 2022 [32] | 16 | −0.18 | 5e6 | 23 | subtracted here | Bonny W–He EAM |
| This work | 7 | −0.12 | 1e7, 1e8 | 10 | rate-matched | Bonny / Zhou / MEAM |
| Daramola 2026 [15] | 15 | −0.07 | 1e7 | 25 | subtracted here | Chen EAM/FS |
| Ji 2023 [20] | 25 | −0.04 | 1e7 | 42 | subtracted by authors | Bonny EAM2 |
| Kazakov 2024 [13] | 55 | +0.04 | 1e8 | 10–40 | not reported | Bonny W–Re EAM |
| Sanwar 2026 [19] | 15 | +0.21 | 3.9e8 | 7 | not reported | Bonny W–H–He EAM |
| Ren 2025 (H-decorated voids) [22] | 20 | +0.24 | 1e7 | 31 | subtracted here | Bonny W–H EAM |

At first sight the ordering follows strain rate: the three studies at $5 \times 10^6$ $s^{-1}$ sit 18–21% low and the two at $10^8$ $s^{-1}$ and above sit high. A closer look separates two effects. Among the studies that do not report $\tau0$, the residual rises steadily with rate (−21%, +4%, +21% at $5 \times 10^6$, $10^8$ and $3.9 \times 10^8$ $s^{-1}$). This is what an unsubtracted, rate-dependent friction stress would produce (Section 4.5). The data of Kazakov et al. [13] illustrate this: their defect-free cell at 1000 K and $10^8$ $s^{-1}$ glides at about 400 MPa (their Fig. 11), so roughly a quarter of their reported 4 nm void strength at that condition is friction. Among the studies that do subtract $\tau0$, the trend is weak, and the low values of the $5 \times 10^6$ $s^{-1}$ group persist ([32], −18%). These studies also have the longest dislocations (23–42 nm) and use three different potentials, so rate alone cannot be isolated from the literature. The study of Ren et al. [22] is an outlier for a physical reason: its voids are decorated with hydrogen, which strengthens them, and it is kept in the table only for completeness. The calibration runs below test the candidate causes directly.

**4.4 Within-study tests of the line-length scaling.** Five studies vary the obstacle spacing along the line while keeping everything else fixed, which tests the $1/L$ dependence that the collapse relies on (Fig. 3). For discrete, strong obstacles the product $\Delta\tau \cdot L$ stays within about 10–25% of its value at the largest spacing: a 3 nm hcp particle over $L$ = 15–55 nm [27], a He–V8 cluster placed one to four times on the same line [32], and a 4 nm void over $L$ = 10–40 nm [13]. The BKS form predicts a slow rise of $\Delta\tau \cdot L$ with $L$ through $\ln \bar{D}$, and the void follows it. Its somewhat steeper rise is what a friction stress included in the values would add, since $\tau 0 \cdot L$ grows with $L$. A Re atmosphere segregated to the dislocation core behaves differently [31]: halving $L$ raises $\Delta\tau$ by only 25%, so $\Delta\tau \cdot L$ falls to 0.63. A continuous atmosphere acts as a friction on the whole line rather than as a set of pinning points, and spacing-based normalisation does not apply to it. A single hydrogen atom on the dislocation line, a weak point obstacle, behaves differently again ([33], 0 K, H-free Peierls stress of 210 MPa subtracted): $\Delta\tau \cdot L$ falls by about half as the spacing grows from 1.8 to 8.9 nm. This is the expected behaviour of weak obstacles, which the line passes with little bowing, so that $\Delta\tau$ decreases more slowly than $1/L$; BKS normalisation, derived for strong obstacles, does not apply to them.

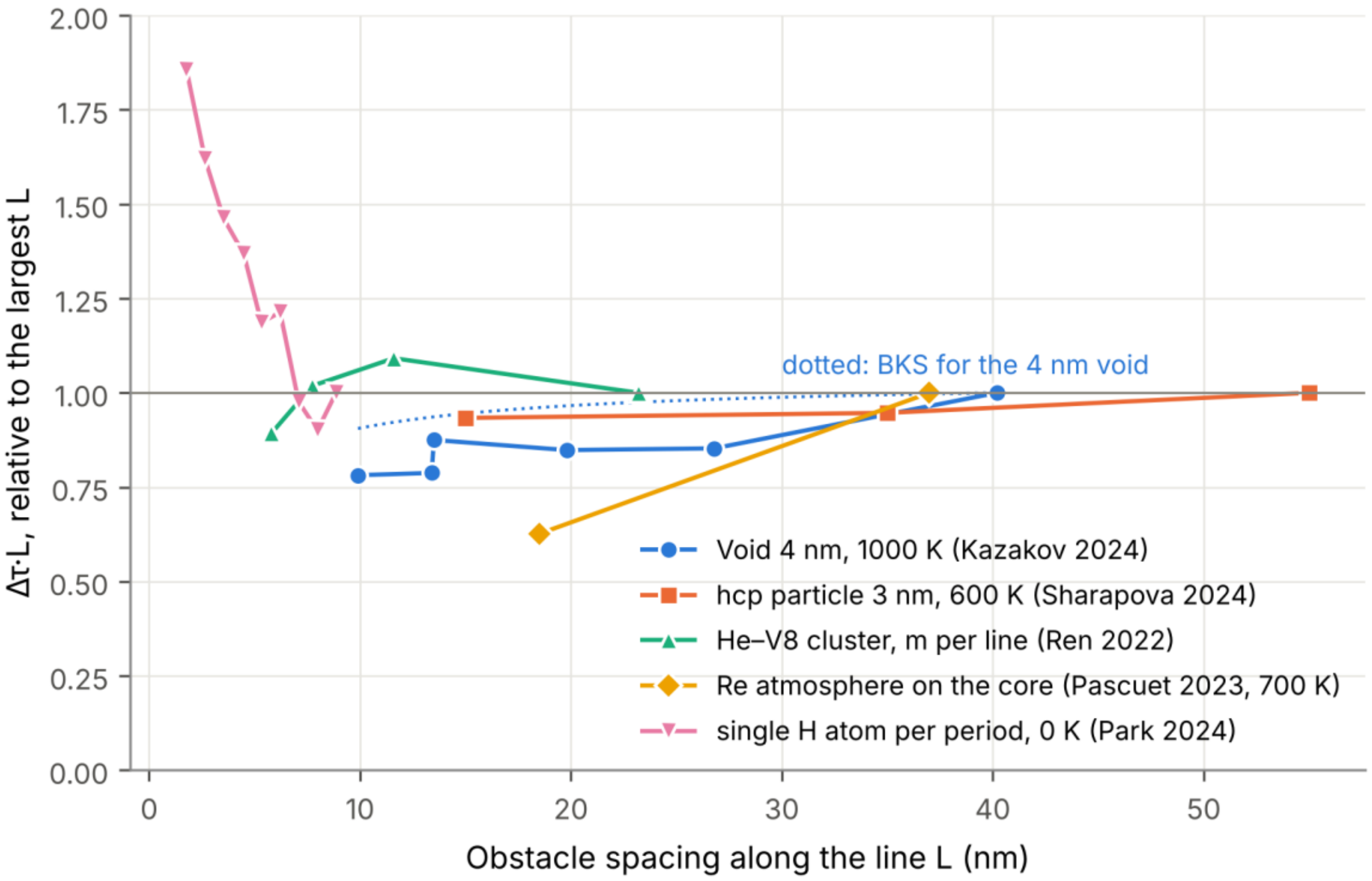

**Fig. 3.** Within-study tests of the line-length scaling: $\Delta\tau \cdot L$ relative to its value at the largest spacing, for a 4 nm void [13], a 3 nm hcp Re particle [27], He–V8 clusters placed one to four times per line [32], a Re atmosphere on the dislocation core [31] and single H atoms on the line at 0 K, with the H-free Peierls stress subtracted [33]. Dotted: BKS prediction for the 4 nm void.

**4.5 Strain rate and potential at fixed geometry.** Fig. 4a shows the stress–strain response of the 2 nm void ($L = 10$ nm, 300 K) for all three potentials. For Bonny, the curves at $10^7$ and $10^8$ $s^{-1}$ lie on top of each other until release, and the peak stresses agree within the seed-to-seed scatter: $\tau_c = 1547 \pm 22$ MPa at $10^8$ $s^{-1}$ and 1498–1526 MPa for three seeds at $10^7$ $s^{-1}$ (Table 3). Zhou behaves the same way ($1525 \pm 25$ and $1500 \pm 19$ MPa). Over $10^7$–$10^8$ $s^{-1}$ the critical stress for this void is therefore rate-independent within 3%, consistent with the vacancy-loop test of [17] over $10^6$–$10^7$ $s^{-1}$.

The friction stress is not rate-independent. In the void-free reference cells $\tau_0$ rises from 8 to 63 MPa (Bonny) and from 19 to 136 MPa (Zhou) between $10^7$ and $10^8$ $s^{-1}$, as the dislocation glides faster and phonon drag grows. Subtracting a rate-matched $\tau_0$ gives $\Delta\tau$ within 2% across both rates for Bonny (Fig. 4b). Using a $\tau_0$ from the wrong rate, or none at all, adds a bias equal to $\tau_0$ itself: about 4–9% for this strong obstacle at $10^8$ $s^{-1}$, and proportionally more for weaker obstacles or higher rates. This accounts for the rate trend among the studies without $\tau_0$ in Table 2.

The interatomic potential matters more. At the same rate ($10^8$ $s^{-1}$), the Zhou EAM gives $\Delta\tau$ 6% below Bonny, and at $10^7$ $s^{-1}$ the two agree (ratio 0.997). The difference at $10^8$ comes entirely from Zhou's larger $\tau_0$. The Lee MEAM gives $\Delta\tau = 1147$ MPa, 23% below Bonny at the same rate, from both a lower peak (1400 MPa) and a much higher friction stress (252 MPa). A change of potential alone thus produces an offset as large as the full spread of study means in Table 2 (Fig. 4b).

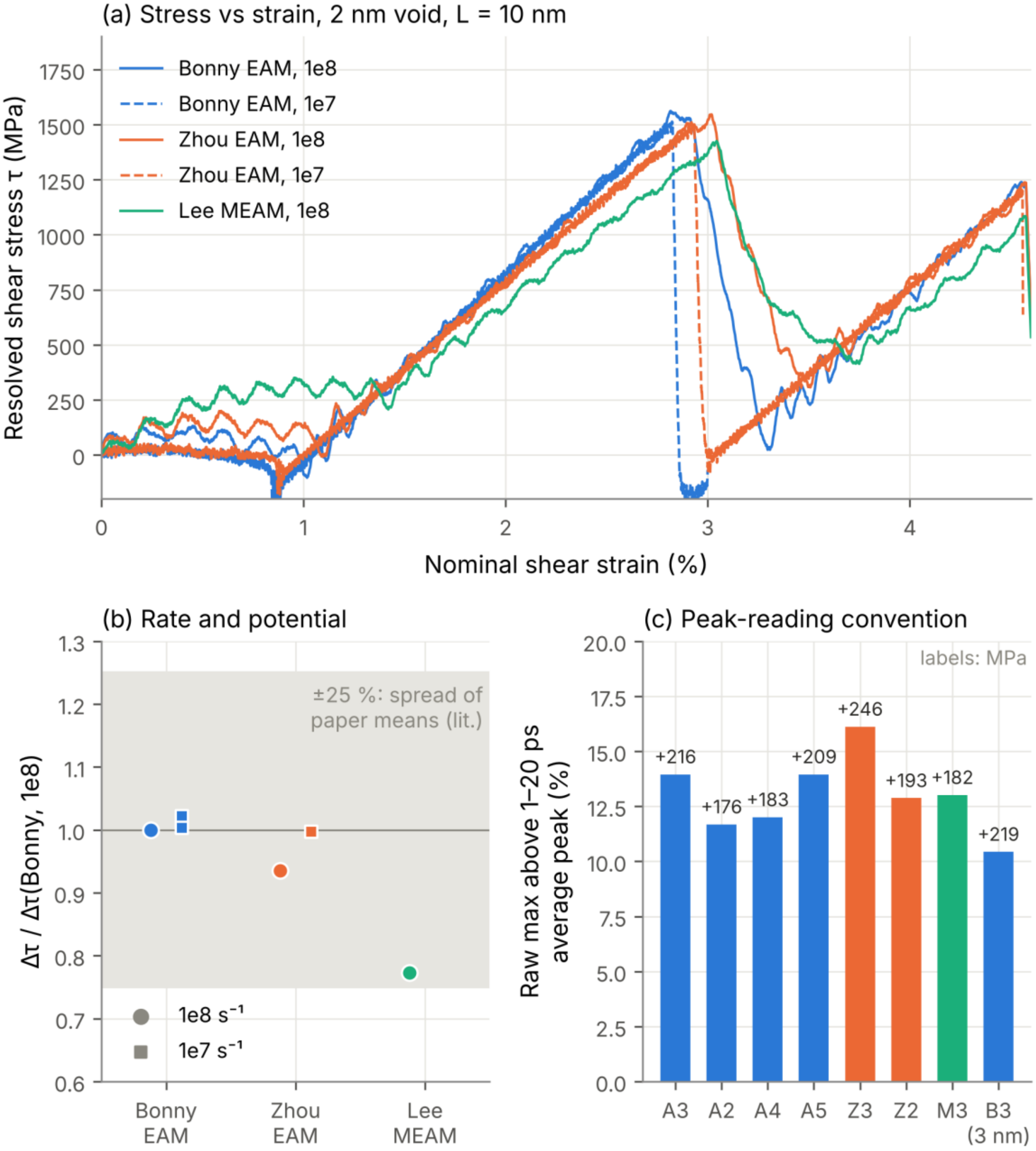

**Fig. 4.** Calibration runs (2 nm void, L = 10 nm, 300 K). (a) Resolved shear stress against nominal shear strain for the three potentials at $10^8$ $s^{-1}$ (solid) and $10^7$ $s^{-1}$ (dashed), 5 ps running average. (b) $\Delta\tau$ relative to Bonny at $10^8$ $s^{-1}$; the shaded band is the spread of study means in the literature. (c) Excess of the raw maximum over the 1–20 ps time-averaged peak, including the 3 nm void (B3); the number above each bar is the same excess in MPa.

**Table 3.** Calibration runs: 2 nm void, edge dislocation, $L = 10$ nm, 300 K. $\tau_c$ is the mean ± s.d. of the peaks of 1–20 ps running averages; $\tau_0$ is the early steady glide stress of the void-free reference at the same rate. MEAM values are converted to the pairwise force basis (Section 3.5). B3 is the 3 nm void (908 vacancies) under the same conditions as A3. A ninth run, a repeat of A3 with the total-force measure (A3c), was used only to calibrate the MEAM conversion and is not listed.

| Run | Potential | Rate ($s^{-1}$) | Seed | $\tau_c$ (MPa) | Raw max (MPa) | $\tau_0$ (MPa) | $\Delta\tau$ (MPa) | $\Delta\tau$ / $\Delta\tau$(A3) |
| --- | --- | --- | --- | --- | --- | --- | --- | --- |
| A3 | Bonny EAM | $10^8$ | 1 | 1547 ± 22 | 1763 | 63 | 1485 | 1.00 |
| A2 | Bonny EAM | $10^7$ | 1 | 1507 ± 13 | 1683 | 8 | 1499 | 1.01 |
| A4 | Bonny EAM | $10^7$ | 2 | 1526 ± 15 | 1709 | 8 | 1517 | 1.02 |
| A5 | Bonny EAM | $10^7$ | 3 | 1498 ± 14 | 1707 | 8 | 1490 | 1.00 |
| Z3 | Zhou EAM | $10^8$ | 1 | 1525 ± 25 | 1771 | 136 | 1389 | 0.94 |
| Z2 | Zhou EAM | $10^7$ | 1 | 1500 ± 19 | 1693 | 19 | 1481 | 1.00 |
| M3 | Lee MEAM | $10^8$ | 1 | 1400 ± 31 | 1582 | 252 | 1147 | 0.77 |
| B3 (3 nm) | Bonny EAM | $10^8$ | 1 | 2098 ± 32 | 2317 | 63 | 2035 | 1.37 |

Increasing the void diameter from 2 to 3 nm at fixed $L$, rate and potential raises $\Delta\tau$ from 1485 to 2035 MPa, a factor of 1.37. The BKS form predicts a factor of 1.18 for this change, through $\ln \bar{D}$ alone, so at fixed line length the size dependence is steeper than the line-tension estimate. A plausible reason is that a larger void occupies a larger fraction of the line ($D/L = 0.3$) and adds the energy of the surface step created when it is cut, which BKS does not include. This is consistent with the steeper size dependence found within individual studies (Section 4.2). Across the literature, where $L$ varies far more than $D$, the collapse is dominated by the $1/L$ factor and is little affected by this; but extrapolating MD strengths to larger voids at fixed spacing with the BKS form alone will underestimate them.

**4.6 Peak reading and mechanism.** MD stress signals at 300 K carry thermal noise, so the peak depends on how it is read. In the steady-glide part of our runs the stress fluctuates with a standard deviation of 80–120 MPa about its 20 ps running mean. The raw maximum of the signal therefore lies 176–246 MPa (10–16%) above the peak of the time-averaged signal in every run (Fig. 4c), roughly twice the noise amplitude, and the excess is nearly the same for the 2 and 3 nm voids and for all three potentials. It is an additive noise offset, not a fraction of $\tau_c$. The averaged peak is insensitive to the averaging window between 5 and 20 ps (changes of at most 3%); longer windows begin to cut into the peak at $10^8$ $s^{-1}$ (−9% at 50 ps) but not at $10^7$ $s^{-1}$ (−1%), which is why we use 1–20 ps. The noise amplitude falls with the area over which the force is summed and rises with temperature, so the size of this offset in other studies depends on their cell and conditions. Most studies state that $\tau_c$ is the peak stress. Where it is not stated whether the signal was averaged before the peak was read, values from different studies may differ by up to this offset, about 10–15% in a cell of our size, and we suggest reporting the averaging used together with $\tau c$.

The bypass mechanism is the same for all three potentials and both rates (Fig. 5). The line wraps around the void until its two arms meet it nearly parallel, then cuts through in its own glide plane. The void is left intact apart from a surface step of one Burgers vector (the number of non-BCC atoms around it changes by −1 to +23), and the departing line carries a short jog one plane below the glide plane, which persists until the next encounter. In two of the six Bonny and Zhou runs at $10^7$ $s^{-1}$ (A4 and Z2), a small point-defect-sized cluster of about nine non-BCC atoms was left near the void; it did not affect $\tau c$. Because the mechanism does not change with potential or rate, the differences in $\Delta\tau$ reflect how strongly each potential resists the same process, and a single multiplicative factor per potential is a reasonable correction.

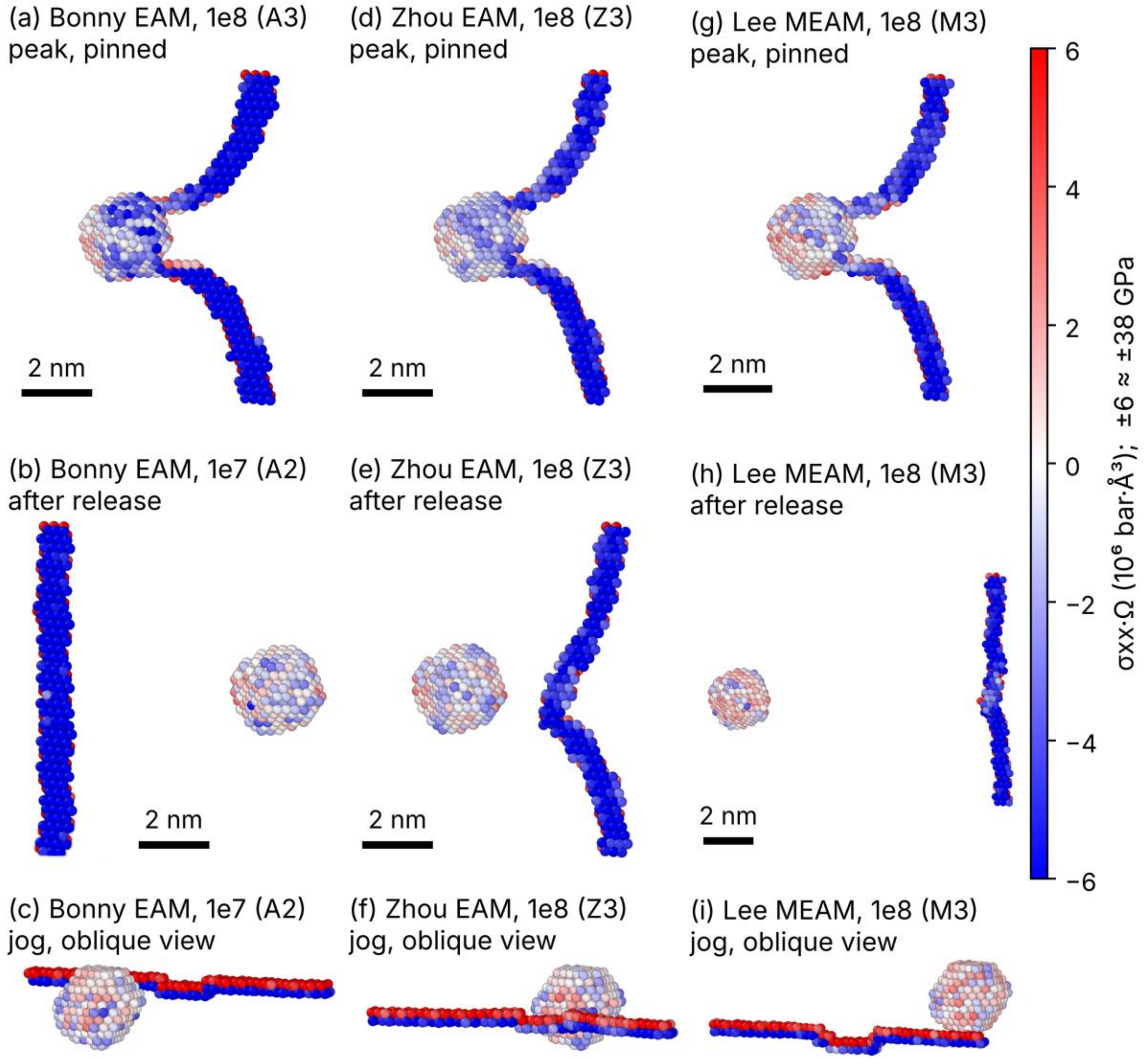

**Fig. 5.** Bypass of the 2 nm void for the three potentials, atoms coloured by per-atom $\sigma xx$ ($x \parallel b$) and shown only where not BCC. Top row: plan view of the glide plane at the stress peak. Middle row: just after release. Bottom row: oblique view of the departing line, showing the jog one plane below the glide plane. Scale bars: 2 nm.

**4.7 A correction scheme.** These results suggest a simple four-step procedure for placing a reported critical stress on a common reference before it is compared or used in a higher-scale model.

1. **Friction.** Subtract the glide stress $\tau_0$ of a defect-free run at the same rate and temperature: $\Delta\tau = \tau_c - \tau_0$. If $\tau_0$ is not reported, estimate it from a defect-free run in the same potential and rate, and treat the value as uncertain by roughly $\tau_0$.
2. **Peak reading.** If $\tau_c$ is the raw maximum of an unaveraged stress signal, subtract the noise offset, about twice the standard deviation of the stress in steady glide (≈200 MPa in our cells at 300 K). Where the noise is not reported, carry it as an uncertainty. This step and step 1 are both subtractions from the total stress, so their order does not matter.
3. **Geometry.** Rescale to a reference line length $L_{ref}$ and size with the BKS form: $\Delta\tau_{ref} = \Delta\tau\,(L/L_{ref}) \ln(\bar{D}_{ref}/b)/\ln(\bar{D}/b)$.
4. **Potential.** Multiply by the ratio of $\Delta\tau$ for a reference potential to that of the potential used. From our runs this ratio is 1.00 for Zhou at $10^7$ $s^{-1}$ (1.07 at $10^8$ $s^{-1}$, where its friction stress is larger) and 1.29 for the Lee MEAM, relative to Bonny. These factors are calibrations for the tested configuration (a 2 nm void, $L = 10$ nm, 300 K); whether they hold for other sizes and temperatures is untested. For other configurations, and for potentials not calibrated here, the potential should be carried as an uncertainty of about ±25% rather than applied as a correction.

The normalised quantity $y = \Delta\tau L/(\mu b)$ is a dimensionless obstacle strength that can be compared across studies. It also connects to the dispersed-barrier hardening (DBH) model, $\Delta\tau = \alpha\mu b/l$, where $l$ is the mean obstacle spacing in the glide plane. In the periodic-array geometry the dislocation meets one obstacle per line length $L$, which is equivalent to a regular square array of obstacles with spacing $L$; for that arrangement $y$ and $\alpha$ coincide. Obstacles in real materials are placed at random, and for a random array of strong obstacles the critical stress is lower than for a regular array of the same mean spacing by a statistical factor of about 0.8–0.9 [34,42]. With that factor, and with $l$ taken as the mean planar spacing $(Nd)^{-1/2}$, $y$ gives an MD-based estimate of $\alpha$; $\alpha$ then depends weakly on the spacing itself, through $\ln \bar{D}$. For a 2 nm void in W at 300 K the fit gives $y \approx 0.37$ at $L = 10$ nm and our Bonny runs give 0.34, so $\alpha \approx$ 0.27–0.33 for a random array at that spacing. Steps 1–4 bound the uncertainty in such a value: rate below $10^8$ $s^{-1}$ contributes little once $\tau_0$ is matched, peak reading up to the noise offset, and the potential up to ~25%. These magnitudes are comparable to the study-to-study spread in Table 2, so they offer plausible explanations for a substantial part of it, although the contribution of each factor cannot be determined uniquely for every published study.

**4.8 Other obstacle classes.** For obstacles that the dislocation can shear, absorb or transform, the BKS scaling is not expected to hold, and the data are best read as trends (Fig. 6). For $½\langle 111\rangle$ loops at 300 K (Fig. 6a), the geometry of the encounter matters more than the size or the nature of the loop. Loops whose Burgers vector is inclined to that of the dislocation strengthen steadily with size, from about 100 to 750 MPa over 1–10 nm. The curves for SIA loops [16] and vacancy loops [17], obtained with different potentials (Chen [43] and Bonny [38] EAMs) at the same line length ($L \approx 40$ nm), lie almost on top of each other. Loops with a parallel Burgers vector, which the dislocation can absorb or shear easily, resist with 10–100 MPa regardless of size. Re precipitates (Fig. 6b) fall mostly below the void line in BKS variables (77% of 248 values; median ratio 0.76). Coherent precipitates, which are sheared, sit at about half of the void value and become weaker at higher temperature. Incoherent hcp particles scatter around the void line, with the largest values from particles that the dislocation must bypass rather than cut. For these classes, the setup corrections of Section 4.7 still apply to friction and peak reading, but the geometry step needs a mechanism-specific law.

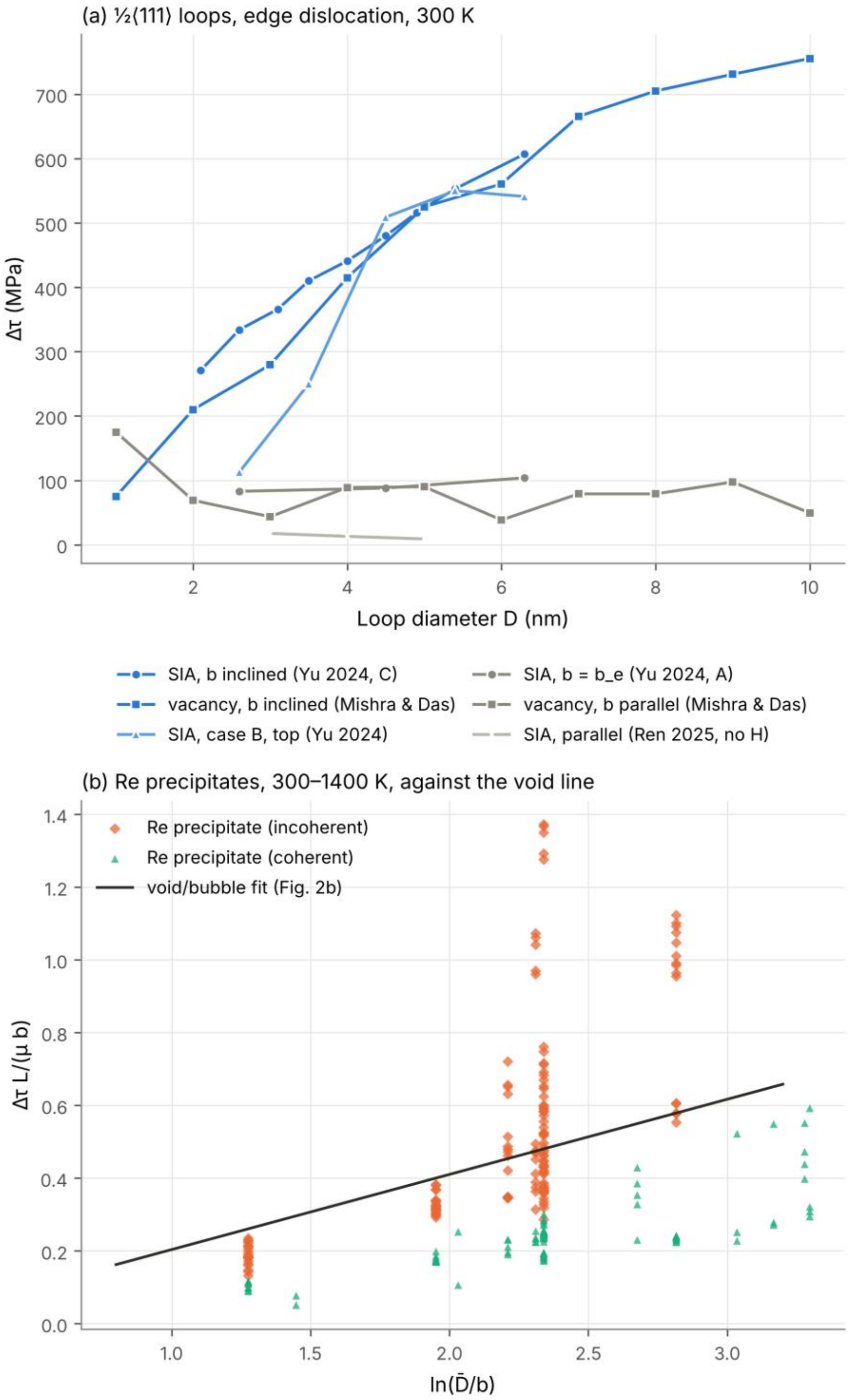

**Fig. 6.** Other obstacle classes. (a) $½\langle 111 \rangle$ loops at 300 K: loops with Burgers vector inclined to that of the dislocation (blue) and parallel to it or glide above the loop (grey) [16,17,22]. (b) Coherent and incoherent Re precipitates in BKS variables, against the void and bubble fit of Fig. 2b [25–27].

**4.9 Can the literature alone identify the causes?** If setup variables explained the study offsets in a transferable way, a model trained on some studies should predict the offset of a study it has not seen. We tested this with gradient-boosted trees and with linear regression, using ten setup and obstacle descriptors ($L$, strain rate, temperature, whether $\tau 0$ was reported, extraction method, potential family, gas-to-vacancy ratio and presence of hydrogen) and leaving out one study at a time. Neither model beats simply predicting the mean residual of the other studies. The leave-one-study-out root-mean-square error of the residual is 0.24 for both the trees and the linear model, against 0.20 for the mean of the other studies; equivalently, $R^2$ for the study means is −0.45, −0.26 and −0.30 respectively (Fig. 7a). The effective number of independent samples is the number of studies, eleven, not the 177 values. Trained on all studies, the trees rank strain rate and line length as the most informative descriptors (Fig. 7b), but the ranking does not transfer. With eleven studies, rate, line length and potential vary together, and no amount of fitting can separate them. This negative result is the reason for the calibration runs: the attribution in Sections 4.5–4.7 rests on controlled simulations, not on correlations within the literature, and a meta-analysis of this kind needs such runs to draw causal conclusions.

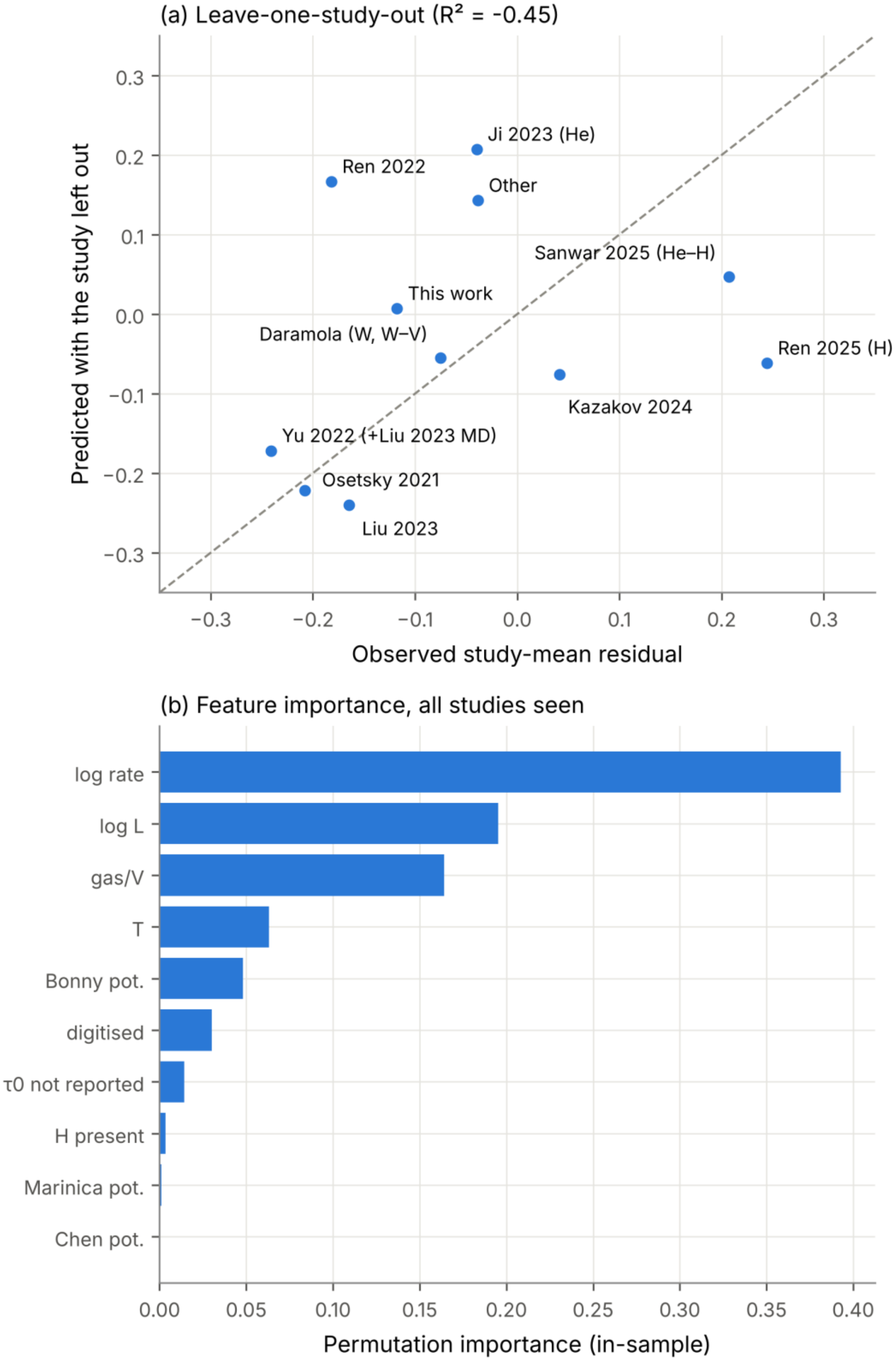

**Fig. 7.** Leave-one-study-out test. (a) Study-mean residual predicted by gradient-boosted trees trained without that study, against the observed value. (b) Permutation importance of the descriptors for the model trained on all studies.

# 5 Discussion

The results rest on three kinds of evidence, which carry different weight. The BKS collapse and the systematic study offsets (Sections 4.1–4.4) come from the literature database and describe what has been published. The rate, friction, peak-reading, potential and size effects (Sections 4.5–4.6) come from controlled simulations in one geometry and establish that these choices can shift a reported strength by the amounts given. The correction scheme and the estimate of $\alpha$ (Section 4.7) are proposals built on both, and are only as general as the calibration behind them.

**5.1 What a reported critical stress means.** The first conclusion is practical: an MD critical stress can be compared with other studies only together with its line length. Across the literature, $L$ alone moves the stress for a given obstacle by a factor of three to four, and it is the main reason why raw values show no size dependence at all. Once geometry is accounted for, published void and bubble strengths in W agree to within about ±20%, which is far better than the raw scatter suggests, and the within-study tests confirm that the $1/L$ scaling holds for strong, discrete obstacles. Normalised values, or equivalently the coefficient $\alpha = \Delta\tau L/\mu b$, are what should be compared between studies and passed to higher-scale models.

**5.2 Where the remaining offsets come from.** The residual offsets are systematic by study, and the controlled runs show that they can arise from at least three setup choices that legitimately differ between studies, each made to suit that study's own purpose. Strain rate does not change the critical stress over $10^7$–$10^8$ $s^{-1}$, in line with the earlier loop test [17] and with the athermal character of strong-obstacle bypass, but it changes the friction stress by a factor of eight. Since $\tau 0$ is available for only about 40% of the values in the database, rate enters the comparison through friction, not through the obstacle. The way the peak is read adds up to ~15%, and the potential up to ~25%. Each of these alone is comparable to the spread between studies. We could not test temperature at fixed geometry, and the low values of the long-$L$, low-rate studies are not fully explained; candidates are the potential (Marinica and Chen EAMs are not among those calibrated here) and the larger fitted slope compared with BKS. The negative result of the data-driven check (Section 4.9) makes the general point: in a literature of this size, setup variables are confounded, and causes can only be attributed with controlled simulations.

**5.3 The role of the potential.** All published W values use EAM-type potentials, and most come from one family. Our MEAM runs show that a different functional form lowers the strength of the same void by 23% while leaving the mechanism unchanged; the line still wraps the void and cuts it in its glide plane. The difference comes both from a lower peak and from a much higher Peierls friction in MEAM. This is a caveat for every hardening model parameterised from MD. The obstacle strengths in current models inherit the choice of potential, and that uncertainty is of the same order as the hardening differences such models are often used to explain. Machine-learned potentials, which reproduce DFT core properties more closely, would be a natural next reference, and the correction scheme gives a way to place their results alongside the existing EAM data.

**5.4 A worked example.** The two 4 nm void values quoted in the Introduction illustrate the correction. Kazakov et al. [13] report 1837 MPa at 600 K, $L = 13.5$ nm and $10^8$ $s^{-1}$, without $\tau 0$; Osetsky [11] reports 411 MPa at 600 K, $L = 42$ nm and $5 \times 10^6$ $s^{-1}$. Subtracting a friction stress of about 60 MPa (our Bonny reference at 300 K and $10^8$ $s^{-1}$) and rescaling to $L = 42$ nm with the BKS form (step 3, factor 0.344) brings the first value to about 610 MPa. The friction stress of their cell at 600 K is not reported; it should lie between our 300 K value and the ≈400 MPa their own defect-free cell shows at 1000 K, and with the upper value the corrected stress is about 490 MPa. If the reported value is a raw peak, removing a noise offset of ≈200 MPa lowers these to 430–540 MPa. The ratio between the two studies therefore falls from 4.5 to between 1.0 and 1.5, depending on the friction and the peak reading. The correction does not reconcile the two values exactly, and the remaining factor of up to 1.5 is informative in itself: it is of the size expected from the change of potential (Bonny W–Re against Marinica) and from the unknown friction at 600 K, and narrowing it would need exactly the information that the reporting checklist below asks for.

**5.5 Reporting MD obstacle strengths.** Placing values from different studies on a common footing needs setup details that are not always required for the purpose of an individual study. To make MD obstacle strengths easier to compare and reuse, we suggest that they be reported together with: (i) the dislocation line length and the box axis it lies along; (ii) the defect-free glide stress at the same rate and temperature, and whether it was subtracted; (iii) the strain rate and how it is defined; (iv) the temperature and thermostat; (v) the potential, with its version and lattice parameter; (vi) the boundary conditions and impact geometry; (vii) the number of independent runs; and (viii) whether the critical stress is a raw or a time-averaged peak, with the averaging window. With these items, future values could be placed on the common reference of Section 4.7 directly, without the estimates used here.

**5.6 Limitations.** The database is dominated by edge dislocations (95% of rows) and EAM potentials, so the conclusions apply to that setting; screw dislocations, $\langle 100 \rangle$ loops and non-EAM potentials remain sparsely covered. BKS normalisation applies to strong, impenetrable obstacles and is not used for shearable precipitates, atmospheres or weak point obstacles. The calibration covers one obstacle geometry, three potentials and two rates, and the potential factors should be read as calibrations for that geometry; temperature, boundary conditions and impact geometry were not varied, and not every potential was run at both rates. About half of the values were digitised from figures; the digitisation error (median 1–2 MPa) is small compared with the effects discussed, but low-confidence rows are flagged in the dataset.

## 6 Conclusions

- A reported MD obstacle strength is a property of the obstacle and the simulation together. We compiled the first database of MD critical stresses for dislocation–obstacle interactions in W, 869 values from 23 studies with their full setups, to separate the two.
- As reported, void and bubble strengths show no size dependence ($R^2 = 0.05$). BKS normalisation collapses them onto a single line ($R^2 = 0.78$; slope 0.21, 95% CI 0.15–0.25, at or modestly above the isotropic $1/2\pi$), and within-study tests confirm that the dislocation line length is the dominant setup variable for strong, discrete obstacles. Within individual studies the size dependence is steeper than the line-tension estimate.
- The remaining study offsets (−21% to +24%) are systematic. Controlled simulations show that several common setup choices produce offsets of the same size: the critical stress is independent of strain rate over $10^7$–$10^8$ $s^{-1}$ while the friction stress is not; reading the raw rather than the averaged peak adds a thermal-noise offset of about 200 MPa (10–16%) in our cells; and the potential changes the obstacle strength by up to 23% with an unchanged mechanism. These are plausible explanations for a substantial part of the inter-study scatter.
- Setup variables are too confounded in the literature for a data-driven model to attribute these offsets; controlled calibration is required.

- We propose a correction to a common reference, a normalised obstacle strength that equals the dispersed-barrier coefficient for a regular obstacle array (and is about 0.8–0.9 times larger than it for a random one), and a reporting checklist for future MD obstacle-strength studies.

## Acknowledgements

This work was supported by the IISc start-up research grant of S. Das. The simulations were run on the group's computing cluster, set up with this grant.

## Data availability

The database, released as W-DOS v1.0 (tungsten dislocation–obstacle strengths: all values with their setup metadata, extraction source and confidence flags), the calibration stress–strain data and the analysis scripts are available at Zenodo, https://doi.org/10.5281/zenodo.25011935.

## Declarations

**CRediT.** S. Das: conceptualisation, methodology, simulations, data curation, formal analysis, writing (original draft, review and editing), funding acquisition.

**Declaration of competing interest.** The author declares no known competing financial interests or personal relationships that could have appeared to influence the work reported in this paper.

**Declaration of generative AI use.** During the preparation of this work the authors used Claude (Anthropic) to improve the language and organisation of the manuscript and to assist with figure preparation. After using this tool, the authors reviewed and edited the content as needed and take full responsibility for the content of the publication.

# Supplementary material for: How much of a simulated obstacle strength is the simulation? Setup bias in molecular dynamics of dislocation–defect interactions in tungsten

Suchandrima Das, Department of Materials Engineering, Indian Institute of Science, Bengaluru 560012, India

## Supplementary material

**Fig. S1 / Table S1. Flow of studies.** Studies were identified by forward citation searches from seven anchor papers, backward searches of reference lists, and keyword searches in Google Scholar and Scopus. 82 full texts were assessed.

| Stage | Studies |
| --- | --- |
| Full texts assessed | 82 |
| Excluded: energetics, binding or trapping only (no gliding dislocation or no critical stress) | 22 |
| Excluded: tensile, nanoindentation, fracture, fatigue, shock or distributed-defect loading (no single-obstacle critical stress) | 17 |
| Excluded: cascades and defect evolution | 7 |
| Excluded: reviews, potential development, experiments, DFT, other matrices, other | 11 |
| Not extracted: values only in supplementary data not obtained (Bonny 2019), or full text not obtained (Karafi 2023) | 2 |
| **Included** | **23** |

**Table S2. Database schema.** One row per simulated condition; 37 fields.

| Group | Fields |
| --- | --- |
| Bookkeeping | entry_id, paper_id |
| Defect | defect_type, defect_detail, defect_size_nm (diameter), defect_size_N, gas_to_vacancy_ratio |
| Dislocation | dislocation_char, glide_plane, burgers_vector |
| Conditions | temperature_K, strain_rate_per_s, interaction_number |
| Geometry | L_line_length_nm (periodic spacing along the line), box_dims_nm (with orientations), n_atoms, impact_geometry |
| Method | potential, potential_family, loading_mode, boundary_method, code |
| Material | alloy_composition |
| Result | tau_c_MPa, tau_c_definition, tau0_MPa, mechanism, defect_after, obstacle_strength_reported, mu_used_GPa |
| Provenance | data_source (figure, table or page), extraction_method, data_file, extracted_by, verified_by, confidence, notes |

**Table S3. Included studies and their setups.** Ranges are over the rows extracted from each study. $\tau_0$: whether the defect-free glide stress was subtracted by the authors, subtracted here from a value in the same study, or not reported.

| Study | Rows | Obstacles | Dislocation | T (K) | L (nm) | Rate ($s^{-1}$) | Potential | $\tau_0$ |
| --- | --- | --- | --- | --- | --- | --- | --- | --- |
| Osetsky 2021 | 14 | void | edge | 300–600 | 42 | 5e6 | Marinica 2013 EAM | not reported |
| Yu 2022 | 8 | void | edge | 300 | 41.9 | 5e6 | Chen 2018 EAM | not reported |
| Kazakov 2024 | 55 | void | edge | 600–1400 | 9.9–40.2 | 1e8 | Bonny 2017 W–Re EAM | not reported |
| Dutta 2010 | 4 | void | edge | 0 | 10.9 | static | Finnis–Sinclair 1984 | subtracted here |
| Daramola 2026 | 45 | void | edge | 300–900 | 25 | 1e7 | Chen EAM/FS (W–V) | subtracted here |
| Yu 2024 | 53 | SIA loop | edge | 300–1000 | 41.9 | 2e6, 1e7 | Chen 2018 EAM | subtracted by authors |
| Mishra & Das 2026 | 41 | vacancy loop | edge | 300 | 40 | 1e6–1e8 | Bonny EAM | subtracted by authors |
| Das 2024 | 10 | He2V–SIA cluster | edge | 300 | 10 | 1e6 | Bonny W–He EAM | subtracted by authors |
| Sanwar 2026 | 18 | He–H bubble | edge | 600–1400 | 7 | 4e8 | Bonny W–H–He EAM | not reported |
| Ji 2023 | 57 | He bubble, void | edge, screw, mixed | 100–900 | 41.5 | 1e7 | Bonny 2014 EAM2 | subtracted by authors |
| Yang 2025 | 5 | Re cluster | screw | 300 | 27.2 | 1e7 | Bonny W–Re EAM | subtracted here |
| Ren 2025 | 50 | H bubble, SIA loop, void | edge | 300 | 30.8 | 1e7 | Bonny W–H EAM | subtracted here |
| Liu 2023 | 3 | void | edge | 300 | 41.9 | 5e6 | Chen 2018 EAM | not reported |
| Yang 2023 | 75 | SIA loop, Re cluster, | edge | 300 | 30.8 | 1e7 | Bonny 2017 W–Re EAM | not reported |

| Study | Rows | Obstacles | Dislocation | T (K) | L (nm) | Rate ($s^{-1}$) | Potential | τ0 |
| --- | --- | --- | --- | --- | --- | --- | --- | --- |
| | | void | | | | | | |
| Osetsky 2022 | 23 | coherent precipitate | edge | 300–1200 | 42 | 5e6 | Bonny 2017 W–Re EAM | not reported |
| Sharapova 2025 | 120 | precipitate | edge | 600–1400 | 15–55 | 1e8 | Bonny 2017 W–Re EAM | not reported |
| Sharapova 2024 | 105 | precipitate | edge | 600–1400 | 15–55 | 1e8 | Bonny 2017 W–Re EAM | not reported |
| Nahavandian 2024 | 1 | ⟨100⟩ loop (off plane) | edge | 0 | 18.5 | static | Marinica 2013 EAM | not reported |
| Liu 2026 | 62 | H cluster | edge | 100–800 | 27.7 | 2e7 | Wang W–H EAM | not reported |
| Lin 2024 | 14 | SIA loop | edge | 318 | 23.1 | 1e7 | Marinica 2013 EAM | not reported |
| Pascuet 2023 | 36 | Re atmosphere | edge | 700–1500 | 18.5–37 | 1e7 | Bonny 2017 W–Re EAM | subtracted here |
| Ren 2022 | 42 | He and He–V clusters, bubbles, voids | edge | 500 | 23.2 | 5e6 | Bonny 2014 W–He EAM | subtracted here |
| Park 2024 | 23 | single H atom | edge, screw | 0 | 1.6–8.9 | static | Wang W–H EAM | see text |

**Fig. S2. Further calibration runs.** (a, b) A3 (Bonny, $10^8$ $s^{-1}$) just after release, shown in two parts of the same frame: the intact void and the straight departing line. (c, d) The small point-defect-sized clusters left near the void in runs A4 and Z2 ($10^7$ $s^{-1}$). (e) The 3 nm void (B3) at the peak: the same wrapping configuration as for 2 nm. (f) B3 after release, with the jog on the departing line. Colour range as in Fig. 5.

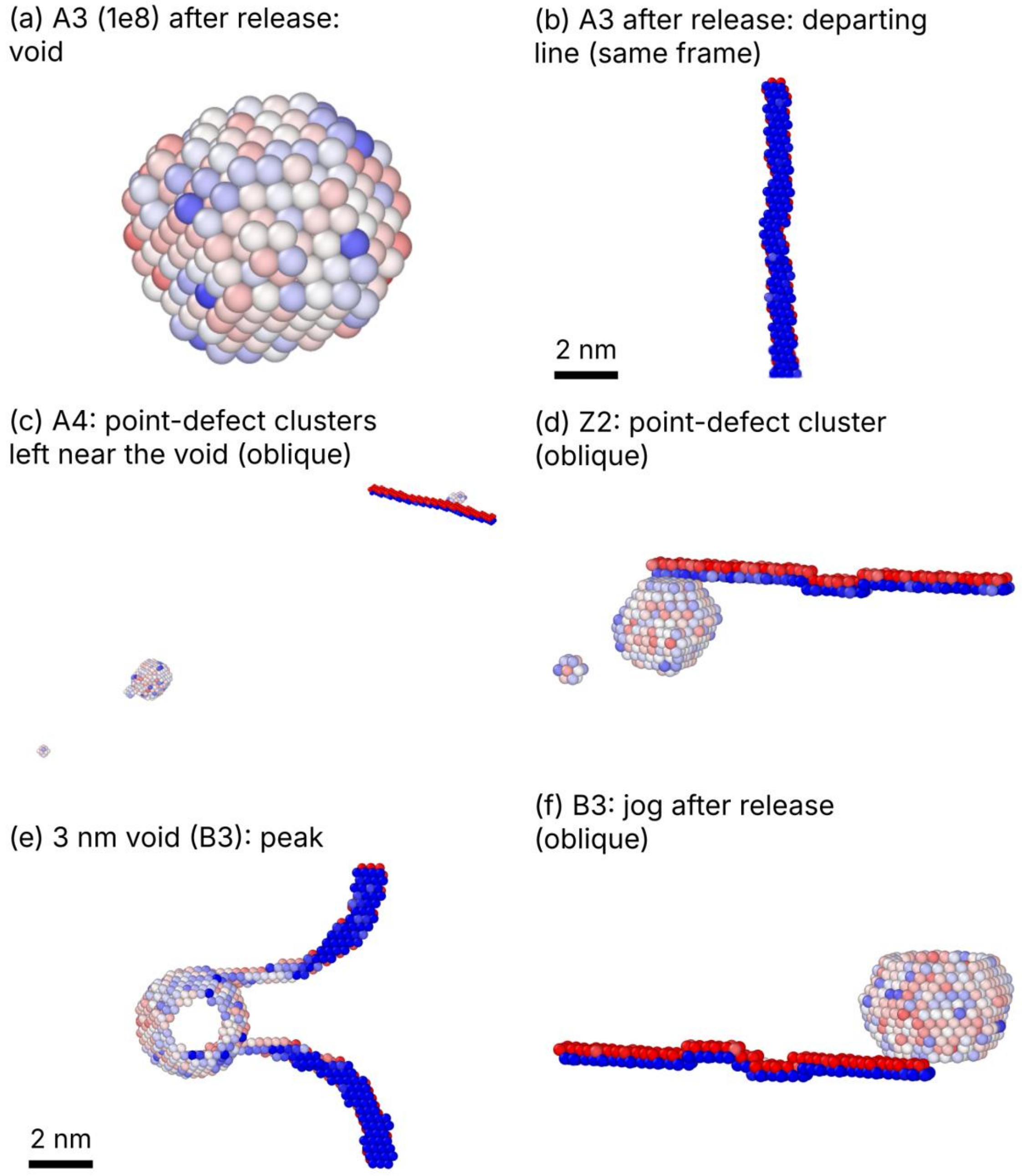

**Table S4. Calibration stress–strain data.** The stress–time series of all runs (stress.csv, with dislocation position) are deposited with the database.